\documentclass[aps,prl,reprint,superscriptaddress,showkeys=false]{revtex4-2}
\usepackage[T1]{fontenc}
\usepackage[utf8]{inputenc}
\usepackage{amsmath,amssymb,bm,graphicx,tikz}
\usetikzlibrary{arrows.meta}
\usepackage[colorlinks=true,allcolors=blue!50!black]{hyperref}

\newcommand{\eps}{\varepsilon}
\newcommand{\dd}{\mathrm{d}}

\newcommand{\curl}{\operatorname{curl}}

\begin{document}
\raggedbottom

\title{General Relativity is Rigid}

\author{Bruce A. Bassett}

\affiliation{Wits MIND Institute and School of Computer Science and Applied Mathematics, University of the Witwatersrand, Johannesburg, South Africa}
\affiliation{School for Data Science and Computational Thinking, University of Stellenbosch, South Africa}
\affiliation{Capitec, Technopark, Stellenbosch, South Africa}

\date{\today}

\begin{abstract}
A spinning ball of pressured fluid can expand while staying spherical in Newtonian gravity. The shearfree conjecture -- open for over five decades -- claims that this is not possible in General Relativity. We provide three proofs of the full conjecture, which  states that every shearfree ($\sigma_{ab} = 0$) perfect fluid with barotropic equation of state $p=p(\rho)$ and $\rho+p\ne0$, must obey $\Theta\omega_a=0$ at every event, where $\Theta$ and $\omega_a$ are the expansion and vorticity. The main obstruction to a proof lay in the fact that successive differentiations of the shear-free constraints  introduce ever higher derivatives of $p(\rho)$, leaving no clear way to close the system at finite order. The proofs here circumvent this obstruction via a moving algebraic fold, spatiotemperal integrability at equal density and conserved circulation. 
\end{abstract}

\maketitle

\textbf{\emph{Introduction}} -- 
With their key contributions to solutions of the Riemann hypothesis \footnote{https://alpo.ge/remark.pdf}, the Navier-Stokes millennium prize problem \cite{{OpenAI2026NS}} and other open problems, AI has shown its ability to undertake groundbreaking mathematical research. This raises two obvious questions: will this transplant naturally into other branches of the sciences and are these kinds of breakthroughs limited to frontier labs able to deploy tens of thousands of autonomous AI agents?   

Here we touch on both questions through a  mesoscale Human–AI collaboration with the goal of resolving one of the longest-standing conjectures in Einstein's theory of general relativity. We use mesoscale to connote a program intermediate  to individual mathematical tasks and frontier lab-scale undertakings. Our investigations encompassed 47 proof strategies across seven broad mathematical families, with a cumulative computational effort of approximately 1000 hours of multi-agent AI compute and culminating in a Lean proof formalisation of approximately 200k lines. Importantly, this was not just the result of a fully autonomous swarm of AI agents: human interaction occurred at hundreds of points and at multiple levels, from sub-hour input that controlled scope, focus and attack targets to high-level harness architecture design and optimisation as discussed in detail in later sections. 
\vspace{0.2cm}

\textbf{\emph{A Five-Decade Question }}--- A small ball of fluid can change in three ways: it can grow, spin, or distort into an ellipsoid. The three corresponding rates are the expansion $\Theta$, the vorticity $\omega_a$ (with $\omega^2=\omega_a\omega^a$) and the shear $\sigma_{ab}$ of the fluid four-velocity $u^a$. A shear-free ($\sigma_{ab}=0$) flow keeps its shape but may still grow and rotate.

In Newtonian gravity a spinning ball of fluid can both rotate and expand without changing shape, i.e. while remaining shearfree, $\sigma_{ab}=0$ \cite{Narlikar,SSS}. The question of whether that is allowed in general relativity, and hence our universe, goes back to G\"odel in 1950 \cite{Godel}. Through a series of increasingly more general calculations \cite{Schucking, Ellis67, TE}, it appeared that general relativity exhibits a deep \emph{rigidity}: shearfree solutions cannot both expand and rotate. 

This culminated in the general statement  \cite{TE, Collins86}: 

\emph{Shear-free Perfect Fluid conjecture} -- Consider a smooth solution of the Einstein
equations in four spacetime dimensions with constant $\Lambda$
and conserved perfect-fluid stress
$T_{ab}=(\rho+p)u_a u_b+p g_{ab}$, where $u^a$ is the fluid 4-velocity and $u^a u_a=-1$.
Assume that on an open set $\sigma_{ab}=0$, $\rho+p\ne0$ and
$p=p(\rho)$ is a smooth function. Then at each event of that set, the expansion
$\Theta=\nabla_a u^a$ and the vorticity vector $\omega_a$ obey
\begin{equation}
 \Theta\,\omega_a=0 \label{eq:conj}
\end{equation}
No sign condition on $\rho+p$ or analyticity assumption on $p$
is required.

Earlier work proved the conjecture for affine pressure laws~\cite{Slobodeanu,VS},
special relations between expansion and density~\cite{LC,Sopuerta}
and aligned acceleration~\cite{WC,VdB}. Linear perturbations
of FLRW with restricted equation of state were studied in Ref.~\cite{NGDE}. For the status of
the general problem, including the objection to an earlier
argument~\cite{GE,VdBComment}, see Ref.~\cite{VdB}. We invoke these results whenever our arguments reduce to one of the cases covered by earlier work. 

\vspace{0.2cm}
\textbf{\emph{Why it is Hard?}} --- Previous proofs exploited the constraints following from imposing
$\sigma_{ab}=0$, repeatedly differentiating them until
a contradiction emerged if $\Theta\omega_a\ne0$.
For a general barotropic equation of state ($p = p(\rho)$) however,
successive differentiation can introduce ever higher
derivatives of p: $p', p''...p^{(n)}$, providing new freedoms that always thwarted the search for a contradiction.

In more detail, using the covariant $1+3$ formalism \cite{ EllisMaartensMacCallum2012, EllisVanElst1999} in the notation of \cite{MB}, with $8\pi G=1$, a barotropic fluid has acceleration $A_a=-D_ap/(\rho+p)$ where the spatial rest-space derivative is $D_a$. Denoting the derivative along the fluid four-velocity $u^a$ with an overdot, the shear-free propagation and constraint equations include the following~\cite{MB}:
\begin{align}
 \dot\omega_{\langle a\rangle}&=\bigl(p'-\tfrac23\bigr)\Theta\,\omega_a, \label{eq:vort}\\
 \tfrac23D_a\Theta&=-\curl\omega_a+2[\omega,A]_a, \label{eq:mom}\\
 H_{ab}&=D_{\langle a}\omega_{b\rangle}+2A_{\langle a}\omega_{b\rangle}, \label{eq:H}\\
 E_{ab}&=D_{\langle a}A_{b\rangle}+A_{\langle a}A_{b\rangle}-\omega_{\langle a}\omega_{b\rangle}, \label{eq:E}
\end{align}
with $E_{ab}$ and $H_{ab}$ the electric and magnetic parts of the Weyl tensor and $p' \equiv \mathrm{d}p/\mathrm{d}\rho$. Angle brackets denote spatial projection on one index and the projected symmetric trace-free part on two indices, and $\curl X_a=\epsilon_{abc}D^bX^c$ and $[X,Y]_a=\epsilon_{abc}X^bY^c$.

Equations~\eqref{eq:H} and~\eqref{eq:E} show what the shear-free assumption constrains: the Weyl curvature is fixed by the acceleration and rotation of the fluid. Their compatibility with the remaining Bianchi identities must be maintained both along the flow and orthogonal to it. For dust, ($A_a=0$), differentiating the constraints, commuting the derivatives and looking for a contradiction terminates after finitely many steps \cite{Ellis67}. For a linear law $p'$ is constant, the integrability conditions are polynomial in a fixed set of kinematic variables, and a long but finite elimination closes \cite{VS}. 

For a general $p(\rho)$, successive differentiation can introduce new derivatives of the pressure law, so the system need not close.
This is the obstacle that has resisted previous attempts of a proof of general rigidity.
\vspace{0.2cm}

{\bf\emph{ Four Routes}} --- We tackle the conjecture by four different routes. The general proofs use density to label events locally on every fluid line but expose different obstructions to a single pressure law: 
\begin{enumerate}
    \item All-orders perturbation theory around general pure solutions (i.e. either $\Theta = 0$ or $\omega_a = 0$). Note this does \textbf{not} provide a general proof but is included for its interesting results on linearisation instability.
    \item A general proof using analytic continuation that exploits a fold point in the analytic continuation of $\Theta$ to prove the conjecture.
    \item A general proof that demands commutativity: different ways of evolving and comparing neighbours must agree.
    \item A general proof that uses rotation to convert spatial constraints into evolutionary constraints: vanishing shear removes the freedom to accommodate constraints through anisotropic deformation. The  barotropic assumption removes the freedom to accommodate constraints through independent pressure variations. 
\end{enumerate}

Although proof 4 shares strong connections to proof 3 we retain it for its potential applications beyond this rigidity context. 

The supplementary AI-written manuscripts covering all proofs exceed 200 pages \cite{SM}. Here we focus on providing an overview of the key ideas that allow a proof, how they differ from earlier attempts and highlight the difference between the three proofs.  Note: our general proofs assume the six existing theorems \cite{VS,VdB,LC,Sopuerta}. The plane example has been verified by an independent coordinate computation and is formalized in the Lean proof assistant \cite{Lean}. 

\vspace{0.2cm}
{\bf Partial Proof 1: \emph{Perturbative Rigidity }}--- As a warm up to the full proofs, 
we ask whether a shear-free expanding
fluid can be set into slow rotation, or a rotating fluid made
to expand gently? We investigate both possibilities,
allowing the geometry, fluid variables and even the
barotropic equation of state to vary, without imposing
any of the symmetries of the background on the
perturbations.

The key observation is that we can investigate the
onset of the missing motion (either $\omega_a \neq 0$ or $\Theta \neq 0$) at an arbitrary perturbative
order without first solving the entire hierarchy of
lower-order perturbations. Suppose, for example, that
rotation first appears at order $r$ about an expanding,
irrotational background. Writing the vorticity propagation
equation (\ref{eq:vort}) as $\dot{\omega}_{\langle a\rangle}=c\omega_a$,
where $c=(p'-2/3)\Theta$, we immediately find that the coefficient of $\epsilon^r$ is:
\begin{equation}
    [c\omega_a]^{[r]}=c_0\omega_a^{[r]},
\end{equation}
since every perturbation of $c$ multiplies a vanishing
lower-order coefficient of vorticity. Thus the first
rotation must satisfy the same linear equations on the
original background, irrespective of how large $r$ is.

On the rotating branch, an analogous simplification is
achieved by differentiating the Einstein equations along
the fluid flow. Exploiting the stationarity of the
background, we isolate the first expansion independently
of all preceding perturbations. The resulting linear
system is remarkably restrictive. For $p'\ne-1/3$,
the field equations determine all second derivatives
of the first expansion from its value and first
derivatives. Consequently, the entire local expansion
perturbation is determined by at most five numbers
specified at a single spacetime event.

We then investigate whether the surviving linear modes
admit consistent nonlinear extensions. At order $2r$,
the square of the proposed motion enters the field
equations, forcing a response in the geometry and
matter variables. Crucially, the same response must
simultaneously satisfy all ten Einstein equations.
By isolating the contributions forced by the first
disturbance, we obtain compatibility conditions that
cannot be evaded by adjusting the remaining perturbations.

These considerations reveal explicit examples of
\emph{linearisation instability} in both directions.
The expanding, plane-symmetric solution of Collins and
Wainwright~\cite{CW} admits an arbitrarily small axial
rotation satisfying all ten linearised Einstein equations.
At second order, however, the square of this rotation
would give a curl on the space of fluid worldlines a
nonzero divergence, a geometric impossibility.
Conversely, for two particular values of $p'$, the
rotating G\"odel universe admits expansion satisfying
all ten linearised Einstein equations, again obstructed
at second order.

More strikingly, in both examples we explicitly
construct perturbations in which the missing motion
first appears at arbitrary order $r$, satisfying all
ten Einstein equations through order $2r-1$, yet
admitting no extension to order $2r$. Thus simultaneous
rotation and expansion can survive perturbative tests
to arbitrarily high finite order.

Although the order at which the contradiction arises
depends on the background, and some exceptional cases
require substantially higher-order compatibility
conditions, we ultimately exclude every possible
finite-order onset of the missing motion. Indeed, for
a fixed equation of state, an expansion first appearing
at order $r$ about any rotating background is excluded
by order $12r$ at the latest.

We thereby establish \emph{all-orders perturbative
rigidity} on both nonzero branches~\cite{SM}, even
when the equation of state is allowed to vary between
members of the perturbative family. An expanding or
contracting irrotational fluid remains irrotational
to every order, while a rotating, expansion-free fluid
remains expansion-free to every order.

\begin{figure}[t]
  \centering
  \includegraphics[width=\columnwidth]{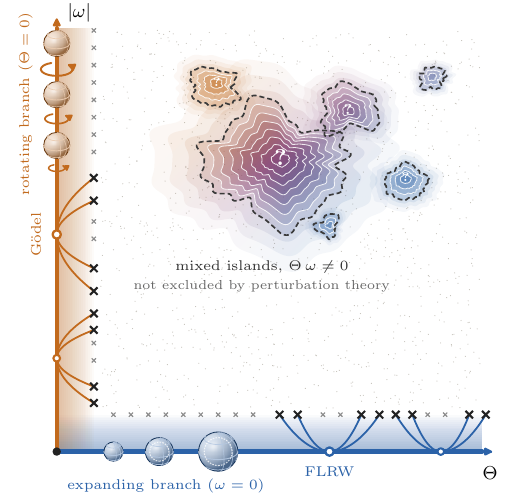}
  \caption{Schematic illustration of the perturbative rigidity of shear-free barotropic fluids in the $(\Theta,|\omega|)$ plane. Starting from a background solution on either branch ($\Theta = 0$ or $\omega=0$) a perturbation of order
  $\varepsilon^{r}$ into the interior may appear a valid solution at that order, but is always obstructed at some higher finite order. This does not preclude, however, 
  mixed solution islands with $\Theta\omega_a\neq0$ that are isolated and not joined to either branch. For that the full proofs are required.}
  \label{fig:rigidity}
\end{figure}

Crucially, this result does not settle the full conjecture: a family away from the pure branches can vanish to all orders in $\eps$, like $e^{-1/\eps^2}$, and be invisible to any perturbative Taylor series analysis. As shown in Fig. (\ref{fig:rigidity}), there may be rotating and expanding islands of solutions that are not connected to either pure branch at all. To exclude these one must work directly where $\Theta\omega_a\neq0$, and there the infinite tower of pressure derivatives has to be tamed in some other way.
\vspace{0.2cm}

{\bf Proof 2: \emph{The Moving Fold }}--- As discussed earlier, the standard approach to proving rigidity follows by differentiating the constraints  following from $\sigma_{ab}=0$ around a generic spacetime point. For general $p(\rho)$ this approach has failed. Instead we can ask: should we be examining a special spacetime event insteadd of a generic one? 

\begin{figure*}[t]
\centering
\includegraphics[width=\textwidth]{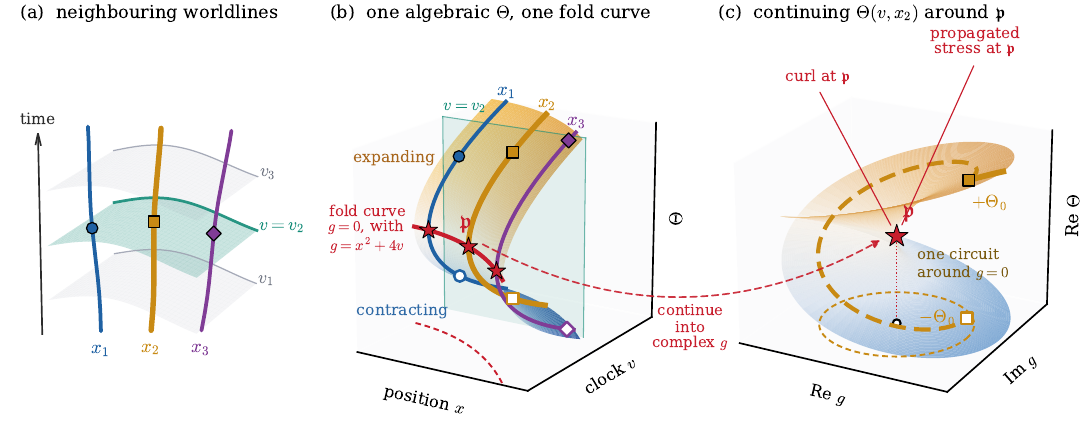}
\caption{A moving fold in the model $\Theta^2 = g = x^2 + 4v$. (a) A common density clock $v$ labels events on neighbouring worldlines $x_i$. (b) The sheets meet at $v = -x^2/4$, which depends on the worldline. A slice can intersect both sheets. (c) At fixed $x_2$, continuation once around $g  = 0$ exchanges the two roots. The arrows indicate two field equations to be compared at the same branch point in the proof. The model has a real fold. Crucially, the proof is not restricted to branch points that are physically realised.}
\label{fig:main}
\end{figure*}

Suppose that expansion and rotation coexist
at an event where $\rho+p\ne0$. Both persist in a neighborhood
where energy conservation gives $\dot\rho=-(\rho+p)\Theta\ne0$.
We can therefore use density as a clock and compare neighboring
fluid elements when they reach the same density Fig.~\ref{fig:main}(a); a common practise in cosmological perturbation theory.

To see how this clock can fail, imagine a simple turnaround  $\Theta_*=0$ at
proper time $\tau_*$, with  $\dot\Theta_*\ne0$.
Thus $\dot\rho_*=0$ and
$\ddot\rho_*=-(\rho_*+p_*)\dot\Theta_*\ne0$. The first term in a Taylor series expansion of $\Theta$ is linear in $\tau-\tau_*$ while that of $\rho$ is quadratic in $\tau-\tau_*$ since $\dot\rho_*=0$. Therefore on the side of $\rho_*$ reached by the fluid,
\begin{equation}
 \Theta=\pm c_*\sqrt{|\rho-\rho_*|}
         +O(|\rho-\rho_*|),\qquad c_*>0 .
 \label{eq:sqrt}
\end{equation}

The expanding and contracting branches meet at a
\emph{fold}; see  Fig.~\ref{fig:main}(b). The significance
of the square root is that the expansion of $\Theta$
about the fold contains half-integer powers of
$|\rho-\rho_*|$. By contrast, the Taylor expansion of
the smooth pressure law $p(\rho)$ contains only integer
powers, no matter how many derivatives we retain. The same is true of every density derivative of $p$.

Consequently, when the field equations are expanded
about the fold, the half-integer powers must cancel
among themselves. No adjustment of the pressure law
can generate a half-integer power on its own. In
particular, the leading half-integer terms depend
only on the values of the pressure coefficients
already present in the equations. Higher derivatives
of the pressure law enter at higher orders. This
allows us to extract new constraints without
continually introducing new unknowns. 

But what if the fluid never turns around? It does not matter. Proof 2 proves that these special fold points must always exist in the analytic continuation even if the physical flow never actually turns around. Because the reduced field equations hold as algebraic identities on the real physical branch, they remain valid on its analytic continuation, so the cancellations required at the fold impose necessary conditions on the original real solution.

Consider neighboring worldlines together, 
Fig.~\ref{fig:main}(a). In this case we show that the field equations constrain their expansion histories to satisfy a common polynomial equation and exclude a rational solution~\cite{SM}. A topological
argument~\cite{Stacks,SM} then establishes that the algebraic
continuation of the physical solution has a branch point
whose location varies from one worldline to another.
Balancing the leading terms in the field equations forces
the branching to have precisely the square-root form of
Eq.~\eqref{eq:sqrt}. The fold will generally lie entirely outside the
physical region; see Fig.~\ref{fig:main}(c), but the field
equations continue to constrain the solution there.

The movement of the fold is crucial. If every fluid element
turned around at the same density, a constraint on the
pressure law at the turnaround would apply at just one
density. As the fold moves from one worldline to another,
it samples different densities. Consequently, once the
spatial variables have been eliminated, any relation
involving only the pressure law and its derivatives must
hold over an entire interval of physical densities. We
therefore obtain a constraint on the functional form of
the equation of state itself.

We can now exploit the distinction between differentiating
\emph{across} and \emph{along} the fold. For example, when
acceleration is oblique to vorticity, one set of field
equations determines a quadratic expression in the spatial
gradient of expansion, suitably normalized, in terms of
the pressure law. Its derivative along the fold is therefore
fixed. Requiring that the pressure is isotropic then independently
determines that same derivative. Agreement between the two
first forces a differential equation for the pressure law
and ultimately requires~\cite{SM}:
\begin{equation}
 13k^2+6k+1=0,\qquad k=3p'(\rho),
\end{equation}
however the left side is manifestly positive so there are no real solutions.

\emph{Rank of the observables.}---When acceleration is instead perpendicular
to vorticity, a Killing field along the rotation axis~\cite{VdB}
leaves two directions in which fluid elements can differ at fixed
density. Can $\Theta$ and $\omega^2$ vary independently in these
directions? This is precisely the condition that the three
observables have rank three,
\begin{equation}
 \dd\rho\wedge\dd\Theta\wedge\dd(\omega^2)\ne0 .
\end{equation}
To test it, step sideways in the fluid rest frame, then move
along the neighboring worldline to recover the starting density.
The corresponding changes are measured by
\begin{equation}
 X_a=D_a\Theta-\frac{\dot\Theta}{\dot\rho}D_a\rho,\qquad
 Y_a=D_a(\omega^2)-\frac{\dot{(\omega^2)}}{\dot\rho}D_a\rho .
 \label{eq:XY}
\end{equation}
This is similar to the Langlois and Vernizzi construction in their nonlinear curvature covector~\cite{LV}.
Subtracting multiples of $\dd\rho$ leaves the three-form
unchanged, so it equals $\dd\rho\wedge X\wedge Y$.
Since $X$ and $Y$ are spatial and $\dot\rho\ne0$,
\begin{equation}
 \dd\rho\wedge\dd\Theta\wedge\dd(\omega^2)=0
 \quad\Longleftrightarrow\quad [X,Y]_a=0 ,
 \label{eq:rank}
\end{equation}
where $[X,Y]_a=\epsilon_{abc}X^bY^c$. The three observables have
rank three precisely where the contours of expansion and rotation
strength cross transversely at fixed density.

In the rank-three case that survives the preliminary reductions,
a spatial curl and the propagated axial stress equation fix the
leading terms at the same fold
[Fig.~\ref{fig:main}(c)]. Differentiating the energy constraint
three times in a regular parameter through the fold leaves a
single nonzero term, a contradiction~\cite{SM}.

On a rank-two patch with both $X$ and $Y$ nonzero, $\Theta$ is
locally a function of $\rho$ and $\omega^2$. The equations force a second Killing field and then
yield either an inconsistent linear system or unequal principal
pressures. If $X$ or $Y$ vanishes on an open set, $\Theta$ or
$\omega^2$, respectively, depends on density alone. These cases
are treated separately~\cite{LC,Sopuerta,SM}.

Earlier results cover acceleration parallel to vorticity, including
zero acceleration~\cite{WC,SSS,VdB}. We treat affine pressure
laws and the exceptional differential laws directly on the real
fluid~\cite{VS,SM}. Since coexistence at one event would persist
on an open region, a contradiction on any smaller open patch
suffices.

\vspace{0.2cm}
\textbf{Proof 3:\emph{ Spatiotemporal Commutator Integrability }}--- The fold
proof just considered compares two branches of the expansion at a common density.
Our 3rd proof stays on the physical branch and asks how the
expansion history of one fluid element constrains that of its
neighbour. At equal density their expansion rates can differ,
but the pressure and all its density derivatives must agree.

\begin{figure}[t]
  \centering
  \includegraphics[width=\columnwidth]{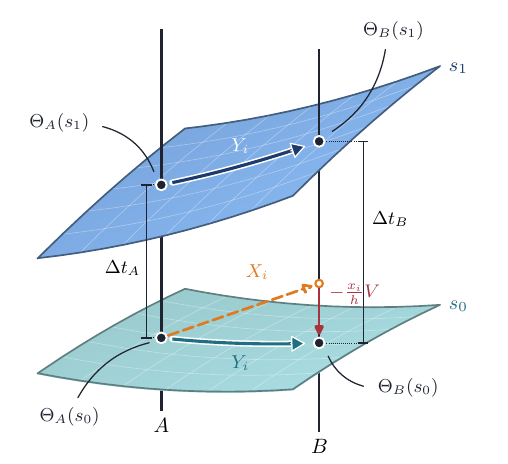}
  \caption{
  The momentum constraint, Eq. (\ref{eq:mom}), fixes the expansion difference between $A$ and $B$ at each density. Evolving the two worldlines with Raychaudhuri's equation must reproduce the change in that difference, with the pressure and all its density derivatives fixed by the same law $p(\rho)$ on both worldlines. The four black dots mark where the expansion $\Theta$ is measured on fluid worldlines $A$ and $B$ at two different densities. The red arrow shifts the endpoint of the dashed step along $B$ until its density matches that on $A$. The density clock $s$ and the rescaling $F>0$ used in Eq.~(15) satisfy $ds=-d\rho/[3(\rho+p)]$ and $d\ln F/ds=3\,dp/d\rho$. }
  \label{fig:equal-density}
\end{figure}

Suppose $\Theta\omega_a\ne0$ in a region where $\rho+p\ne0$.
Energy conservation gives $\dot\rho=-(\rho+p)\Theta\ne0$, so we
can use density as a local clock. Follow two fluid elements $A$ and
$B$ from $\rho_0$ to $\rho_1$. They may take different proper times
to get there. The four measurements of $\Theta$ in
Fig.~\ref{fig:equal-density} form the commutative square
\[
\begin{array}{@{}c@{\quad}c@{\quad}c@{}}
 \Theta_A(\rho_0)
 &\xrightarrow{\;\text{compare at }\rho_0\;}
 &\Theta_B(\rho_0)\\[3pt]
 \big\downarrow\rlap{\kern3pt\scriptsize follow $A$}
 &&
 \llap{\scriptsize follow $B$\kern3pt}\big\downarrow\\[3pt]
 \Theta_A(\rho_1)
 &\xrightarrow{\;\text{compare at }\rho_1\;}
 &\Theta_B(\rho_1).
\end{array}
\]
Across each row we measure the difference in expansion between
the two elements. Down each column we measure the change in
expansion of one element. \emph{The change in the difference
between neighbours must equal the difference between their
individual changes.}

To make this comparison locally, let $y$ label the worldlines
and measure proper time $\tau$ from the surface $\rho=\rho_0$.
Then
$u^a=(\partial/\partial\tau)^a_y$ is the fluid velocity and
$\xi^a=(\partial/\partial y)^a_\tau$ connects events at equal proper
time. Following ~\cite{MB}, we write
$\dot f=u^a\nabla_a f$ and $D_a f=(\delta_a{}^b+u_a u^b)\nabla_b f$.

We now use $(\rho,y)$ as coordinates. We define $\mathcal T$
to differentiate down a column in the commutative diagram, per unit change in density,
and $\delta_\rho$ to differentiate across a row in the commutative diagram, at fixed density.
For any scalar $f$,
\begin{equation}
\begin{aligned}
 \mathcal T f &\equiv
 \left.\frac{\partial f}{\partial\rho}\right|_y
 =\frac{\dot f}{\dot\rho},\\
 \delta_\rho f &\equiv
 \left.\frac{\partial f}{\partial y}\right|_\rho
 =\xi^a\!\left(D_a f-\frac{\dot f}{\dot\rho}D_a\rho\right).
\end{aligned}
\label{eq:sfc-density-directions}
\end{equation}
The subtraction shifts the comparison point along $B$ until
its density matches that on $A$. Since these are coordinate
derivatives, they commute. The differential form of the commutative square, applied to the exact local expansion rate $\Theta$ is
\begin{equation}
 \mathcal T(\delta_\rho\Theta)=\delta_\rho(\mathcal T\Theta).
 \label{eq:sfc-density-square}
\end{equation}
This commutator has precedent in the literature: Enqvist \emph{et al.} gave the explicit
two-worldline construction~\cite{Enqvist07}, Langlois and Vernizzi developed a nonlinear covariant
description for the integrated
expansion~\cite{LV} and Zimdahl introduced a variable related to our \(\delta_\rho\Theta\) \cite{Zimdahl97}. 

Why should an identity - valid for every smooth scalar - constrain
the fluid? The shear-free momentum constraint fixes how $\Theta$
varies across the flow, while Raychaudhuri's equation governs its
evolution along the flow. Equation~\eqref{eq:sfc-density-square}
requires these predictions to agree for a single pressure law
$p=p(\rho)$. Writing
$p^{(n)}=d^np/d\rho^n$, we have
\begin{equation}
 \mathcal T p^{(n)}=p^{(n+1)},\qquad
 \delta_\rho p^{(n)}=0\quad(n\geq0).
 \label{eq:sfc-common-law}
\end{equation}
Differentiating along $A$ can introduce a new pressure derivative.
Once its value is fixed on $A$, there is no freedom to adjust
it on $B$ at the same density.

\emph{How the contradiction arises.}---Suppose we choose a
pressure law that makes the first row of the square consistent
with the spatial constraints. As we follow $A$ and $B$, the same
constraints must hold in the second row, whatever density we
choose for $\rho_1$. Can one pressure law achieve this?\par\nopagebreak[4]

Consider the regular oblique case, in which the acceleration has
components both along and perpendicular to the vorticity. Write
$k=3\,dp/d\rho$. If $k$ varies, requiring the constraints to
hold at every density leaves just one possible evolution for
the slope~\cite{SM},
$dk/ds=k(k-1)$, where $s$ is the density clock of
Fig.~
\ref{fig:equal-density}. With the rescaling $F$ defined
there, energy conservation then gives
\begin{equation}
 F^2(\rho+p)=C\,\frac{k^3}{(k-1)^2},\qquad C\ne0 .
 \label{eq:sfc-enthalpy}
\end{equation}

The crucial feature is the \emph{square} in the denominator.
For the two rows to be consistent, the change in expansion
inferred from the momentum constraint must agree with that
predicted by the scalar Einstein equation. Reducing the difference between the two predictions by the curvature quadratic leaves a relation linear in the physical root. The root is nonrational over the joint field of clock and worldline data, so the constant coefficient must vanish separately. This gives the necessary condition~\cite{SM}:
\begin{equation}
 \underbrace{\frac{G(k)}{k-1}}_{\text{geometry}}
 +\underbrace{\frac{M(k)}{(k-1)^2}}_{\text{matter}}=0 .
 \label{eq:sfc-pole-test}
\end{equation}
On a fixed worldline the numerators $G$ and $M$ are rational
functions of $k$, both finite at $k=1$. Why do the denominators
differ? Eliminating the expansion requires one division by a
curvature coefficient that vanishes linearly at $k=1$. This
gives the geometry at most one factor of $k-1$ in the
denominator. The matter term retains both factors from
Eq.~\eqref{eq:sfc-enthalpy}, with $M(1)=3C/8\ne0$.

The fluid need never reach $k=1$. Since $k$ varies, the two
terms must cancel on an interval. Clearing denominators gives
a polynomial that vanishes on that interval and hence vanishes
identically. We can therefore multiply
Eq.~\eqref{eq:sfc-pole-test} by $(k-1)^2$ and evaluate the
result at $k=1$. This gives
\[
 0=\underbrace{\left.(k-1)G(k)\right|_{k=1}}_{0}
   +\underbrace{M(1)}_{3C/8}\ne0 .
\]
The geometric contribution vanishes for every choice of the
spatial data. The matter contribution is nonzero. Thus even
the last admissible pressure law fails in this case. The
Supplemental Material treats the remaining cases~\cite{SM}.
The argument stays on the physical branch throughout.

\vspace{0.2cm}

\providecommand{\SFCCircHref}[2]{\ifdefined\href\href{#1}{#2}\else#2\fi}

\vspace{0.2cm}
\textbf{Proof 4:\emph{ Circulation and Geometric Rigidity }}---The previous
proof compared neighbours at equal density. Now consider a ring of
fluid elements. Starting at an event on $A$, choose the simultaneous
event on $B$ in $A$'s rest frame. Repeat from $B$ to $C$ in $B$'s
frame, and so on round the ring. Back at $A$, does its clock show
the original time?

Rotation can bring us back to $A$ at a different event.
For a small ring of proper area $\mathcal A$ perpendicular to the
vorticity, the time offset and the change in expansion are, to
leading order,
\[
 |\Delta\tau|=2\omega\mathcal A,\qquad
 \Delta\Theta=\dot\Theta\,\Delta\tau ,
\]
where $\omega$ is the vorticity magnitude. By comparing neighbours
we have measured a time derivative on a single worldline.

For an infinitesimal ring carried by the shear-free fluid,
Kelvin's circulation theorem~\cite{Gourgoulhon2006Kelvin} gives
\begin{equation}
 \frac{\omega\mathcal A}{F}=\mathrm{constant},\qquad
 d\ln F=-\frac{dp}{\rho+p}.
 \label{eq:sfc-circulation}
\end{equation}
This law alone allows contraction. Halving the area would double
$\omega/F$.

Now consider all the rings together. With zero shear, every
infinitesimal separation $\ell$ at a given event satisfies
$\dot\ell/\ell=\Theta/3=\dot s$. Hence $e^{-s}\ell$ defines a
fixed metric on the space of worldlines \cite{VS,Slobodeanu}.
Each point represents one fluid element and each loop a material
ring. The Einstein equations must reproduce the curvature of this
\emph{same metric at every density}.

\begin{figure*}[t]
  \centering
  \includegraphics[width=\textwidth]{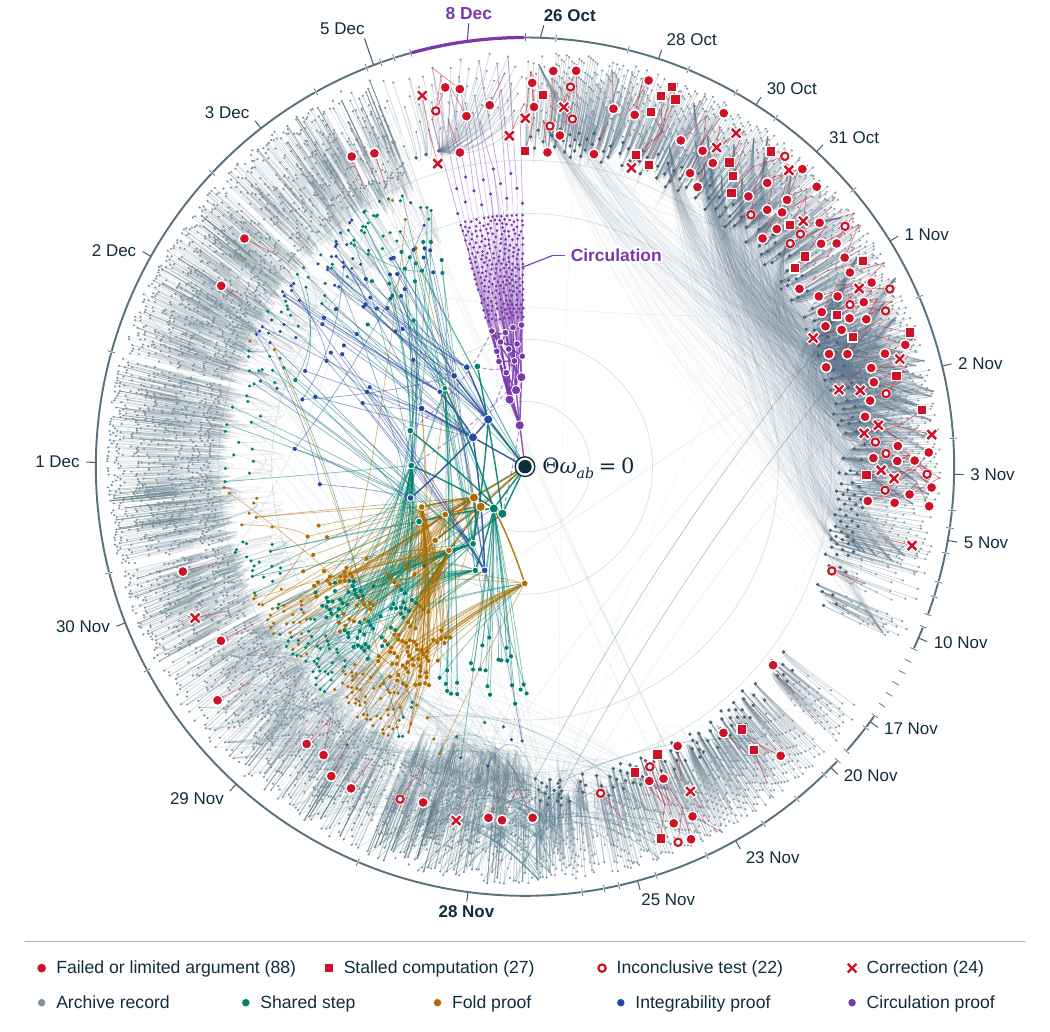}
  \caption{Research history and connections for the proofs of the shear-free perfect fluid conjecture,
26 October--8 December 2026. Time runs clockwise from the top, with
wider sectors allocated to days with more recorded activity (not zero activity from 10-17 November). Grey
points represent archived research records. Coloured points trace
the fold, integrability and circulation arguments towards the central
result $\Theta\omega_{ab}=0$, with radial position reflecting their
role in the proofs. Red symbols indicate 161 documented setbacks
and corrections. Recording coverage varied over time. Dark Blue:	Results specific to the integrability proof;
Green: Results shared by both proofs; Gold: Results specific to the fold proof; Purple: Results related to the circulation proof.}
  \label{fig:proof_progression}
\end{figure*}

How many independent expansion histories can this geometry
support? Plot $S=\Theta^2$ against $\rho$, one curve per
worldline $y$. In the example of Sec.~15 of the circulation
supplement~\cite{SFCCirculation}, $dp/d\rho$ varies and every
curve has the form
\begin{equation}
 S(\rho,y)=\sum_{i=1}^{4}c_i(y)\,f_i(\rho).
 \label{eq:sfc-four-curves}
\end{equation}
The pressure law fixes the four functions $f_i$. Comparing
neighbours at fixed density changes only the coefficients $c_i$.
Even repeated differences must therefore be combinations of the
same four functions.

In the nondegenerate case of Sec.~15 of the circulation supplement~\cite{SFCCirculation}, the momentum constraints make the span of the actual profiles invariant under $\delta=\eta(v)\partial_v-2\eta_{,v}$, where $v$ is the density clock. At a double zero $v_*$ of $\eta$, write $x=v-v_*$ and normalize $\eta=x^2+O(x^3)$. Acting on a profile with leading term $cx^n$, $\delta$ gives a leading term $(n-4)cx^{n+1}$ for $0\le n<4$. Since $S(v_*,y)\ne0$,
\[
\begin{array}{c|ccccc}
 & S & \delta S & \delta^2 S & \delta^3 S & \delta^4 S\\ \hline
 \text{Leading power} & 1 & x & x^2 & x^3 & x^4
\end{array}
\]
These five curves are linearly independent. In any proposed linear
relation, the lowest power present has nothing to cancel it.
Yet Eq.~\eqref{eq:sfc-four-curves} allows at most four.

In the exceptional case the remaining equations force
$dp/d\rho=0$ or $1/3$, contradicting the assumed variation of
the slope. The supplement treats the other cases
separately~\cite{SFCCirculation}. Thus $\Theta\omega_a=0$ follows
locally, without invoking a singularity theorem.

Interestingly there is a  link with
\SFCCircHref{https://cdn.openai.com/pdf/32d9f210-8b73-45e0-91bc-82a30aef8a9a/navier-stokes.pdf\#page=3}{OpenAI's proof of finite-time blowup
for the forced Navier--Stokes equations}~\cite{OpenAI2026NS}: return to the shrinking ring. In the axisymmetric background
flow, a circle of radius $r$ has circulation $\Gamma=2\pi r u_\phi$.
As $r$ decreases, the azimuthal speed $u_\phi$ can grow even
if $\Gamma$ falls. Inflow carries angular momentum towards
the axis against outward viscous transport, and
\SFCCircHref{https://cdn.openai.com/pdf/32d9f210-8b73-45e0-91bc-82a30aef8a9a/navier-stokes.pdf\#page=6}{shear amplifies the pulses}
that sustain the flow. Here the shear vanishes, yet
Eq.~\eqref{eq:sfc-circulation} still permits a rotating ring
to contract. The obstruction arises when the Einstein equations
must hold for \emph{all} the rings in the same geometry.

\vspace{0.2cm}

\begin{figure*}[t]
  \centering  \includegraphics[width=\textwidth]{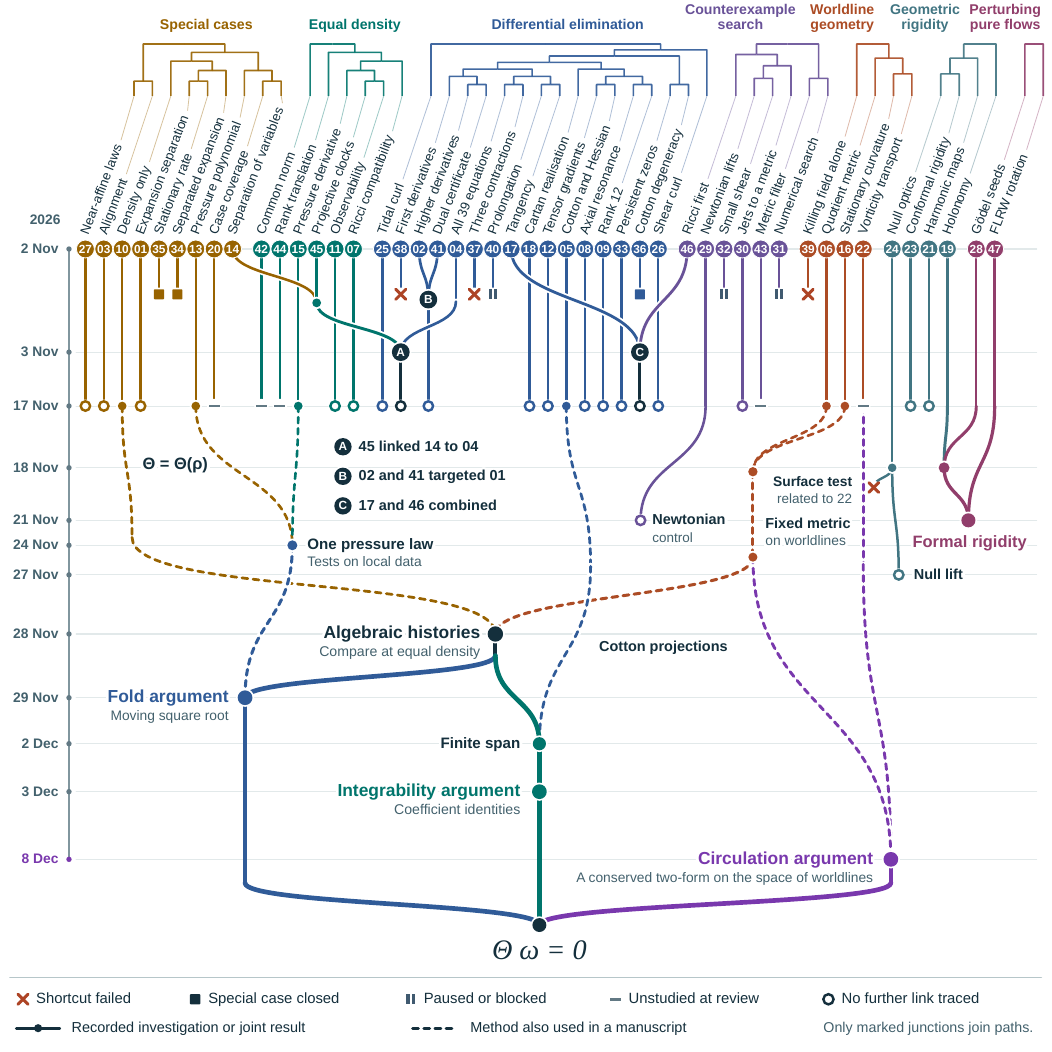}
  \caption{Convergence of 47 research strategies towards the
shear-free perfect fluid conjecture. Strategies are grouped by
methodological similarity, with time running downwards on a
non-uniform scale. Solid lines trace documented investigations
and joint results, while dashed lines indicate methods subsequently
used in the written proofs. Only marked junctions connect paths.
The perturbative rigidity result is shown separately from the
three arguments for the unrestricted conjecture:
fold, integrability and conserved circulation.}
  \label{fig:proof_hierarchy}
\end{figure*}

\textbf{\emph{Evolution of the Research}}--- Although it is not central to the main results of the paper it is interesting to briefly examine the evolution of the research leading to the proofs over the six weeks from 26 October-8 December 2026. By 2 November all 47 research strategies across 7 broad families had been developed, documented and begun. Their evolution and links are shown in Fig. \ref{fig:proof_hierarchy}. Another useful view is provided by Fig. \ref{fig:proof_progression} which shows progress towards the proofs over time (dates are shown on the outside as an angular coordinate). Each point represents a research document or knowledge graph entry and its radial coordinate inversely measures how directly the material supports the final mathematical proofs (further away is less relevant). It took 26 days to prove perturbative rigidity, 8 more days to find the first general proof (moving fold), and only 9 days to find the remaining two proofs. 

Little apparent progress was made from 26 Oct - 27 November, but this was laying the groundwork for the subsequent proofs.  Of the 161 recorded ``incidents", 114 fell between 26 October and 3 November inclusive. Those 114 included 17 of the 24 recorded corrections and genuine errors that were caught (incidents are shown in red in Fig. \ref{fig:proof_progression}). 

\vspace{0.2cm}
\textbf{\emph{Conclusions}.}--- A spinning ball of fluid can expand while keeping its shape in Newtonian
gravity. We have proved that Einstein's equations lack this flexibility excluding simultaneous expansion/contraction and rotation in four spacetime dimensions for every smooth barotropic perfect fluid with $\rho+p\ne0$. $\Theta\omega_a=0$ holds throughout any
shear-free region settling a conjecture open for more than five decades.

The underlying obstruction can nevertheless remain hidden to arbitrarily high
perturbative order. For any $r\geq 1$, one can construct perturbations of expanding
FLRW or rotating G\"odel backgrounds in which the missing motion first
appears at order $r$. These perturbations satisfy the field equations
through order $2r-1$, and hence appear to be valid solutions,  but admit no extension to order $2r$ and are thus ruled out. The case
$r=1$ is an instance of linearisation instability, and the cases $r>1$
give higher-order analogues.

The key difficulty in proving the general conjecture was that each differentiation could introduce another
derivative of the unknown pressure law, $p(\rho)$. The three general proofs introduced here exploit
a restriction that survives every differentiation: the same function
$p(\rho)$ must describe the whole fluid. As a fold moves from one
worldline to the next, a condition at a branch point becomes a
restriction on the pressure law over a range of densities. Comparing
neighbours at equal density requires the momentum constraint and
Raychaudhuri's equation to predict the same change in their expansion
difference. In the generic case, requiring agreement over an entire interval of
densities fixes how the pressure slope $dp/d\rho$ must vary, and the
remaining Einstein equations are incompatible with that requirement
if the fluid both expands and rotates.

Conserved circulation shows the incompatibility in a
different way. In the nondegenerate case, the field equations require
five independent profiles for $\Theta^2$ while the pressure law  only allows four. Comparing what one unknown function (in this case $p(\rho)$) must do
along several histories to remain consistent may well prove useful in other field theory situations. We are therefore optimistic that the techniques developed here will be of broader utility than simply proving one conjecture.

Over six weeks, a human--AI collaboration explored 47 proof strategies
at modest direct financial cost. The wider social cost of this way of
working remains unclear. To our knowledge, this is the first resolution of a long-standing conjecture in general relativity or
cosmology to be accompanied by a Lean~4 proof that others can check
independently.

Finally, the proofs raise a natural  question about dimension. In two and in four spatial dimensions, we explicitly found shear-free dust solutions to  Einstein's equations that  that rotate and expand. We conjecture that these are the only spatial
dimensions in which a shear-free barotropic perfect fluid can sustain
both motions.

\vspace{0.2cm}

\textbf{\emph{Acknowledgments}} --- 
I thank George Ellis for first introducing me to this beautiful conjecture in the 1990s, and to George, Roy Maartens and many others for sharing a long journey through covariant cosmology. I thank Amy Rouillard for comments on the draft and Cédric Deffayet and the GRACES group for hosting an extended visit at ENS that reignited my interest in applying AI to cosmology and gravity. The author acknowledges Anthropic for AI access through their AI for Science program.  

\vspace{0.2cm}

\textbf{\emph{Artefact availability}}--- The full proof manuscripts, codes that reproduce symbolic computations and the full Lean 4 verification are  available at https://github.com/bruc314/Shear-Free-Conjecture/

\vspace{0.35cm}

\textbf{\emph{AI use and author contributions}}--- This work began on 26 October 2026 and all proofs were completed by 8 December. AI was fundamental to all results: in particular ChatGPT and Claude created the analytic continuation fold proof without the author contributing any significant ideas. The author does claim credit for initiating the perturbative rigidity attack, for proposing the commutative integrability approach (unaware of the existing related literature) and for initiating what became the 4th (circulation) proof. The latter two proofs originated from the author's attempt to understand the moving fold proof and its relation to the singularity theorems and were driven by the goal of finding proofs that do not need analytic continuation. 

The author's other contributions were primarily strategic, meta-level and managerial. These included co-designing the agent collaboration harness, as well as the knowledge graph and the SoP. It also involved a seemingly endless amount of agent ``cat herding", providing suggestions for alternative meta-strategies when the agents inevitably got stuck and, crucially, on-the-fly fine-tuning of attack scope \& ambition. The latter was particularly important as often ChatGPT agents would downgrade to low-reward, low-risk tasks such as
excluding measure-zero solutions sets -- e.g. proving $\Theta \omega_a = 0$ when $p = \alpha \rho^2$ for rational $\alpha$. It is important to also point out that the AI models did make mistakes. At least 24 were internally discovered by ChatGPT in subsequent checks, and ChatGPT did find regular errors in Claude's validations, so internal and external validation of claims remains crucial and will become even more so as fewer and fewer results can be directly checked by humans. 

Nevertheless the importance of the AI in achieving these results cannot be overstated. Approximately 80\% of all AI time went to GPT-6.2 Astra which was the workhorse of research exploration and the main driver of proof generation. The exception was the fold proof which was a genuine collaboration between GPT-6.2 and Fable 5.2, with each making key contributions to discovering the final proof. Fable 5.2 and, to a lesser extent Opus 5.5, were used  extensively to audit and independently verify results, including the Lean proof. 

\vspace{0.2cm}
\textbf{\emph{Lean Verification}} --- The 200k line Lean formalisation was created by GPT-6.2 Astra and was subjected to extensive internal verification and independent adversarial audits using Astra and Claude (both Fable 5.2 and Opus 5.5). Independent verification time was approximately 7 hours. 

The complete public source distribution was independently rebuilt in separate clean environments without reuse of project-generated compiled objects. Transitive dependency analysis of the principal theorems confirmed reliance only on the standard Lean foundational axioms (`propext', `Classical.choice' and `Quot.sound'), with no project-specific axioms or unproved placeholders. Independently formulated theorem statements, direct theorem applications and adversarial negative controls tested for inadvertent strengthening of the hypotheses, weakening of the conclusions and vacuous definitions. 

Physical and computational controls included Gödel and FLRW solutions, contracting configurations, negative enthalpy and nonanalytic equations of state. Particular attention was given to exceptional cases and the passage from the coordinate formulation to the intrinsic Lorentzian manifold theorem. A separate classical mathematical audit established that the supplied geometric and conservation requirements are satisfied by conventional smooth Einstein–Euler solutions. These complementary validations address both the logical correctness of the formal proof and its fidelity to the intended physical conjecture.

Lean verifies the theorem under its encoded assumptions and quantifiers. There is a known issue with AI agents reward hacking to shortcut Lean verification. To guard against this, our internal adversarial audits independently restated the physical assumptions, replayed the proof, and checked that removing Einstein’s equation permits a shear-free fluid to both expand and rotate. However, this only safeguards against fairly simplistic reward hacking. Nevertheless, it excludes the most obvious attacks.

\end{document}